\documentclass[
    amsmath,amssymb,
    10pt, 14paper,
    superscriptaddress,
    aps,prd,
    showkeys,
    showpacs,
    nofootinbib
]{revtex4-2}

\usepackage{bm}

\usepackage{graphicx}
\usepackage[caption=false]{subfig}
\usepackage{mathtools}
\usepackage[breaklinks,colorlinks]{hyperref}
\usepackage{placeins}

\hypersetup{%
,urlcolor=blue
,citecolor=blue
,linkcolor=blue
}

\numberwithin{equation}{section}

\begin{document}

\title{Nonlinear dynamics of vortex and string networks in a pseudo-Hermitian theory}
\author{R. A. Battye}
\affiliation{Jodrell Bank Centre for Astrophysics, Department of Physics and Astronomy, University of Manchester, Manchester M13 9PL, UK}, 
\author{S. J. Cotterill}
\affiliation{Jodrell Bank Centre for Astrophysics, Department of Physics and Astronomy, University of Manchester, Manchester M13 9PL, UK}
\author{P. Millington}
\affiliation{Department of Physics and Astronomy, University of Manchester, Manchester M13 9PL, UK}
\date{December 2026}

\begin{abstract}
We investigate the nonlinear dynamics of vortex and string networks in a pseudo-Hermitian complex scalar field theory. Previous work established that the vortex solutions of this model can exhibit a long-lived linear instability, even when the homogeneous vacuum lies in the unbroken regime of the underlying antilinear symmetry. We extend this analysis by simulating the full nonlinear field dynamics, and consider the formation and subsequent evolution of vortex and string networks seeded from random initial conditions. First, we confirm that topological defects do indeed form dynamically in this pseudo-Hermitian setting. Second, we show that the stability of isolated vortices is not, by itself, a good predictor of the behaviour of the simulated networks:\ instabilities can be seen to develop in network simulations even in the absence of a corresponding instability of the isolated vortex. This instability was previously argued to result from the breaking of spacetime translational invariance, and hence the antilinear symmetry. Here, we present evidence that the behaviour of the simulated networks can be tamed by sufficient frictional forces, such as the Hubble damping present in expanding spacetimes.  This further evidences the phenomenological relevance of pseudo-Hermitian field theories to cosmological settings.
\end{abstract}

\maketitle

\section{Introduction}

Hermiticity is often assumed to be a basic consistency requirement when constructing a field theory, limiting us to Hermitian Hamiltonians and bases of states that are normalisable with respect to the Dirac inner product. A consequence of this construction is that it leads to real, bounded spectra and unitary time evolution.

However, it is now well established that this paradigm is overly restrictive, and Hermiticity is not a necessary condition to obtain physically viable quantum theories~\cite{Bender:1998ke, Bender:1998gh, Mostafazadeh:2001jk, Mostafazadeh:2001nr, Mostafazadeh:2002id, Bender:2002vv}, with many examples of pseudo-Hermitian field theories appearing in the literature, including the $i\varphi^3$ theory~\cite{Bender:2004sa, Bender:2004vn, Bender:2012ea, Bender:2013qp, Li:2024xms}, the negative quartic scalar theory~\cite{Bender:2006wt, Shalaby:2006fh, Shalaby:2009xda, Ai:2022csx} and its continuations to non-integer powers~\cite{Bender:2018pbv,Felski:2021evi,Ai:2022olh}, $\mathcal{PT}$-symmetric massive Thirring and sine--Gordon theories~\cite{Bender:2005hf}, a non-Hermitian Yukawa theory~\cite{Alexandre:2020bet}, theories with non-Hermitian mass mixing~\cite{PhysRevD.96.065027, Alexandre:2020gah, Alexandre:2022uns}, $\mathcal{PT}$-symmetric generalisations of quantum electrodynamics~\cite{Alexandre:2015kra}, supersymmetric non-Hermitian theories~\cite{Alexandre:2020wki}, and symplectic~\cite{LeClair:2007iy} and second-order fermions~\cite{Ferro-Hernandez:2023ymz}. The viability of \emph{pseudo-Hermitian} theories rests on the existence of more general antilinear symmetries~\cite{Mannheim:2015hto}, of which $\mathcal{PT}$ symmetry~\cite{Bender:2005tb} --- the combined action of parity $\mathcal{P}$ and time-reversal $\mathcal{T}$, with the latter effected by an antilinear operator --- is a common example. When this antilinear symmetry is exact, the theory possesses a real spectrum, there exists a positive-definite inner product for the energy eigenstates, and we can construct a (pseudo-)unitary time evolution. When this antilinear symmetry is broken, the spectrum contains complex-conjugate pairs of energy eigenvalues. The latter regime, which is the focus of this work, cannot be replicated by a Hermitian theory, and it offers the potential for unique physical phenomena.

In a previous work~\cite{Battye:2025seo}, we identified that pseudo-Hermitian complex scalar field theories that support topological defects, namely vortices and strings, can be driven into the regime of broken antilinear symmetry by inhomogeneous configurations. More specifically, the background enters the equations of motion of fluctuations as effective spacetime-dependent parameters. These were identified in Refs.~\cite{Chernodub:2021waz, Chernodub:2024lkr} to give rise to mode-dependent exceptional points. The local spectrum can then contain unstable modes even where fluctuations around the homogeneous vacuum sit in the stable regime of exact antilinear symmetry. This provides a mechanism by which a topological defect can become unstable despite the apparent stability of the homogeneous vacuum.

This behaviour was demonstrated within the same pseudo-Hermitian model that we consider in this paper, where we constructed the vortex solutions first identified by the authors of Ref.~\cite{Begun:2022ufc} and analysed their linear stability~\cite{Battye:2025seo}. Two parameter sets were considered, denoted P1 and P2, where the former possessed a fluctuation spectrum that contained a genuinely complex-conjugate pair of eigenvalues, indicating the presence of an instability, while no complex eigenvalues were found in the latter. Field theory simulations were also performed, which corroborated our semi-analytic expectations on the growth rate of the instability. There, we were able to trace the instability back to the passage of the fluctuation matrix through an exceptional point in a small radial interval around the vortex.

The existence of these two classes of vortex solutions raises interesting questions concerning the nonlinear field evolution in physical settings.
In contexts such as cosmological phase transitions, defects are not produced as isolated static solutions with small perturbations, but a complicated network of vortices and antivortices, which can be far removed from the idealised background considered in our previous work~\cite{Battye:2025seo}. Moreover, where an instability is present, it is not clear whether this will continue to grow and destroy any resemblance of the field configuration to a vortex solution, or if nonlinear effects kick in to limit the growth and produce some other, exotic solitonic state.

In this work, we investigate these questions by evolving the pseudo-Hermitian complex scalar field theory from random initial conditions to mimic a cosmological phase transition, comparing the pseudo-Hermitian theory to a related, ab-initio Hermitian theory with the same potential parameters. This complements a growing body of work on non-perturbative classical solutions in non-Hermitian field theories, including 't Hooft--Polyakov monopoles~\cite{Fring:2020xpi}, complex BPS solitons~\cite{Fring:2020wrj, Correa:2021pwi}, complex solitons in the Bullough--Dodd model~\cite{Correa:2021hfj, Correa:2022yjt}, and the vortex solutions on which this work focuses~\cite{Begun:2022ufc}.

Our simulations show that defects do indeed form dynamically in a non-Hermitian theory. However, in a static spacetime, we see evidence of a dynamical instability of the simulated network. This \emph{nonlinear} instability arises for both parameter sets P1 and P2, and it is therefore not well predicted by the \emph{linear} instability of the isolated vortex solutions examined previously. Turning to expanding spacetimes, where the expansion leads to damping and the dilution of spatial inhomogeneity, we are able to tame this nonlinear instability, finding power-law scaling consistent with Hermitian networks of defects. Thus, we conclude that pseudo-Hermitian field theories offer phenomenologically viable models in cosmological settings, even in their regime of broken antilinear symmetry.

\section{Setup of the pseudo-Hermitian field theory}
\label{sec: theory}

The class of field theories that we consider have the following equations of motion for the classical, $c$-number complex scalar fields $\phi_1$ and $\phi_2$:
\begin{subequations}
    \label{eq:EoMs}
\begin{align}
    \Box\phi_1 + m_1^2\phi_1 - \epsilon m_3^2\phi_2 + 2\lambda_1|\phi_1|^2\phi_1 &= 0 \,, \\
    \Box\phi_2 + m_2^2\phi_2 - m_3^2\phi_1 + 2\lambda_2|\phi_2|^2\phi_2 &= 0 \,,
\end{align}
\end{subequations}
where $m_1^2$, $m_2^2$, $m_3^2$, $\lambda_1$ and $\lambda_2$ are all real parameters, $\epsilon$ is a book-keeping parameter that takes $\pm 1$, and we work in Lorentzian spacetime with the mostly minus metric convention, $g_{\mu\nu} = {\rm diag}(+,-,-,-)$. If $\epsilon = 1$, the theory is Hermitian. Instead, if $\epsilon=-1$, the theory is pseudo-Hermitian, with the non-Hermiticity manifest in the relative sign in the mass mixing terms (proportional to $m_3^2$) between each of the two equations of motion.  For our purposes, it is sufficient to consider only the classical equations of motion~\eqref{eq:EoMs}. We therefore take a dynamical systems perspective, and do not concern ourselves with the underlying action principle or variational procedure, where the $\mathcal{PT}$ symmetry of the classical field theory can be made manifest. Further details can be found in Ref.~\cite{Battye:2025seo} (see also Refs.~\cite{PhysRevD.96.065027, Mannheim:2018dur, Alexandre:2020gah, Sablevice:2023odu}).

In an expanding cosmological background, the equations of motion~\eqref{eq:EoMs} take the following forms:
%
\begin{subequations}
    \label{eq: expanding EoMs}
\begin{align}
    \Ddot{\phi}_1 + \alpha\frac{\Dot{a}}{a}\Dot{\phi}_1 - \nabla^2\phi_1 + a^\beta\left[ m_1^2\phi_1 - \epsilon m_3^2\phi_2 + 2\lambda_1|\phi_1|^2\phi_1 \right] &= 0 \,, \\
    \Ddot{\phi}_2 + \alpha\frac{\Dot{a}}{a}\Dot{\phi}_2 - \nabla^2\phi_2 + a^\beta\left[ m_2^2\phi_2 - m_3^2\phi_1 + 2\lambda_2|\phi_2|^2\phi_2 \right] &= 0 \,,
\end{align}
\end{subequations}
%
where dots represent derivatives with respect to conformal time $\tau$, $a = a(\tau)$ is the scale factor, and $\nabla^2$ is the comoving Laplacian\footnote{We note that the de Sitter phase of the FLRW line element is symmetric under $\tau\to -\tau$, such that the $\mathcal{PT}$ symmetry persists in these coordinates \cite{Copeland:2025qiu}.}. Here, we have introduced the parameters $\alpha$ and $\beta$, which take $d-1$ and $2$, respectively, in $d$ spatial dimensions. 

The two parameter sets studied in this work are
\begin{subequations}
    \label{eq: param sets}
\begin{align}
\mathrm{P1}:&\qquad m_1^2=-1\,,\quad m_2^2=1\,,\quad m_3^2=0.1\,,\quad \lambda_1=\lambda_2=1\,,\\
\mathrm{P2}:&\qquad m_1^2=-1\,,\quad m_2^2=4\,,\quad m_3^2=1.5\,,\quad \lambda_1=\lambda_2=1\,,
\end{align}
\end{subequations}
which are the same parameter sets studied in Ref.~\cite{Battye:2025seo}; P1 was first introduced in Ref.~\cite{Begun:2022ufc}. While the homogeneous vacuum state has been shown to be perturbatively stable for both parameter sets, isolated vortices in P1 are unstable, whereas no evidence of any instabilities has been found in P2.

The model possesses a global $U(1)$ symmetry, $\phi_i \to e^{i\Lambda}\phi_i$. Spontaneous breaking of this $U(1)$ symmetry gives a vacuum manifold with the topology of $S^1$, permitting vortex solutions. While the terminology ``vacuum manifold'' is retained for convenience, it need not coincide with the set of global minima of a conventional positive-definite energy functional in the case of a non-Hermitian theory. Nevertheless, the topological classification of the defects follows from the winding of the $U(1)$ phase around a closed spatial loop and during the corresponding phase transition, vortices are still expected to form via the Kibble mechanism~\cite{Kibble:1976sj} (see Refs.~\cite{V&Sbook,M&Sbook} for more detail on cosmic strings and topological defects, in general). 

The spontaneous breaking of both global and local $U(1)$ symmetries of this model has previously been considered in the context of the Goldstone theorem~\cite{Alexandre:2018uol, Fring:2019hue, Fring:2019xgw} and the Higgs mechanism~\cite{Mannheim:2018dur, Alexandre:2018xyy, Alexandre:2019jdb, Fring:2020bvr}, but the formation and evolution of the resulting networks of topological defects has not previously been studied, as we aim to do in this work. The conserved current due to the $U(1)$ symmetry is given by (see, e.g., Refs.~\cite{Alexandre:2018uol, Mannheim:2018dur})
\begin{align}
    j^\mu = i[\phi_1\partial^\mu\phi_1^* - \phi_1^*\partial^\mu\phi_1 +\epsilon \phi_2\partial^\mu\phi_2^* - \epsilon \phi_2^*\partial^\mu\phi_2] \,,
\end{align}
while the conserved energy-momentum tensor is~\cite{Battye:2025seo}
\begin{align}
    T^{\mu\nu} &= \left(\partial^\mu\phi_1^*\partial^\nu\phi_1 + \partial^\nu\phi_1^*\partial^\mu\phi_1\right) + \epsilon\left(\partial^\mu\phi_2^*\partial^\nu\phi_2 + \partial^\nu\phi_2^*\partial^\mu\phi_2\right) \nonumber\\&\phantom{=} - g^{\mu\nu}\left[\partial_{\alpha}\phi_1^*\partial^{\alpha}\phi_1-m_1^2|\phi_1|^2-\lambda_1|\phi_1|^4+\epsilon\left(\partial_{\alpha}\phi_2^*\partial^{\alpha}\phi_2-m_2^2|\phi_2|^2-\lambda_2|\phi_2|^4\right)+\epsilon m_3^2(\phi_1^*\phi_2+\phi_2^*\phi_1)\right] \,.
    \label{eq: conserved energy-momentum}
\end{align}
The corresponding total charge and energy,
\begin{equation}
Q=\int {\rm d}^dx\,j^0\,,\qquad E=\int {\rm d}^dx\,T^{00}\,,
\label{eq:QE}
\end{equation}
are conserved in Minkowski spacetime for the continuum theory and also provide useful diagnostics during numerical simulations. Crucially, for the non-Hermitian case ($\epsilon=-1$), the energy is not positive definite nor bounded from below due to the wrong-sign kinetic terms. Despite this, the vacuum state has been shown to be perturbatively stable~\cite{Begun:2022ufc} in certain regions of parameter space, as a result of the exact $\mathcal{PT}$ symmetry. Even so, it is the ability to shift energy between the two fields that allows the instabilities with which this work is concerned to develop as a result of $\mathcal{PT}$-breaking~\cite{Battye:2025seo}.

\section{Network Simulations}

In a cosmological context, a network of cosmic strings can be expected to form following an appropriate phase transition in the early Universe. For standard (Hermitian) cosmic strings, these networks are expected to reach a scaling regime in which the total length of strings in the network decreases as $L \propto t^{-2}$ \cite{KIBBLE1985227,Martins:1995tg,PhysRevLett.82.4578}, although there has been some debate surrounding the possibility for logarithmic violations in the case of global strings \cite{Gorghetto:2018myk,Gorghetto:2020qws,Hindmarsh:2019csc,Correia:2024cpk}. It is natural to wonder whether the instability that we found in Ref.~\cite{Battye:2025seo} would manifest itself in a string network and, if so, how this might affect the network properties. Therefore, simulations can first be used to demonstrate that the defects do indeed form following a phase transition, and second to investigate whether non-Hermitian string networks scale like their Hermitian counterparts.

We can model this phase transition by randomly assigning small initial field values in Fourier space using a white-noise spectrum, where we choose to impose a maximum wavenumber of $|\mathbf{k}| = 2\pi$, corresponding to half the Nyquist frequency, such that very small scale modes are not excited. All velocities are initially set to zero. We repeat our simulations, using the same initial conditions, across a handful of Hermitian and pseudo-Hermitian models, and additionally for static and expanding backgrounds. In the static cases, we impose an initial period of damped evolution, up to a quarter of the light-crossing time, which allows the system to relax towards the vacuum state, while in the expanding cases we find that this is unnecessary as Hubble damping proves to be sufficient.

Performing simulations on a comoving grid in an expanding background results in the width of the strings and any relevant length scales in the problem shrinking relative to the lattice spacing. This presents a technical challenge as there is an effective loss of resolving power as the simulation progresses. One way to circumvent this issue is to use the PRS or ``fat string" algorithm \cite{1989ApJ...347..590P}, which artificially enlarges these length scales, proportionally with the scale factor. It has been claimed \cite{1989ApJ...347..590P,Sousa:2010zza,Moore:2001px} that using $\alpha = d$ and $\beta = 0$ in Eq~\eqref{eq: expanding EoMs} results in a network with very similar properties to the physical case with $\alpha = d-1$ and $\beta = 2$. This is a very appealing proposition, especially since we are particularly interested in the long-term behaviour of the system, so we have chosen to perform our expanding universe simulations with this modification. Our results should therefore be interpreted with this caveat in mind. Mathematically, one could consider this simply as a system with a time-dependent damping as the additional dilution effect has been removed. Moreover, this has the benefit of isolating the time dependence of the damping as the sole difference between the static and PRS simulations.

\subsection{2D}

We start by considering the dynamics in a universe with only two spatial dimensions. This simplification makes it much easier to visualise any processes that occur in our simulations and makes the strings (called vortices in 2D) point-like rather than line-like. We perform our simulations on a grid with $4096^2$ points and a grid spacing of $\Delta x = 0.25$ in both directions, while timesteps proceed with jumps of $\Delta t = 0.05$. All length-scales are in units of $|m_1|^{-1}$ which can always be kept fixed via rescaling. 

Periodic boundary conditions are applied at the edges of the box, which naturally imposes a critical time $t_{\rm LC} = L/2$, where $L$ is the side length of the box. This is known as the light-crossing time and corresponds to the time at which information emitted from any given point has had sufficient time to traverse half way around the closed geometry of the grid and interact with information emitted in the opposing direction. This is typically taken to be the end point of simulations of this kind due to this unphysical interaction and the scaling behaviour of the network should not generally be expected to continue beyond this time.

Since $\phi_1 = \phi_2 = 0$ at the centre of the vortex solution, we can attempt to estimate the number of vortices in the simulation at a given time by counting the number of locations where this occurs. There are two caveats to this, which can contaminate this measure. First, there can be other processes throughout the simulation that cause the fields to simultaneously pass through zero, which are not associated with a vortex. This can result in an artificially enlarged vortex number. Second, we can think of the vortex solution as a vortex in $\phi_1$ that is strongly coupled to a vortex in $\phi_2$, with a line-like (or sheet-like in 3D) structure linking the two, due to the $m_3^2$ term in the potential \cite{Son:2001td,kasamatsu2004vortex}. The tension in this structure causes the two vortices to be attracted to each other and with no substantial opposing forces this results in a static state with the two vortices superimposed. However, in a dynamical simulation, we will be observing excited states, which may not exhibit exactly coincident vortices; it is likely that they will be oscillating about the underlying solution to some degree. This can cause an underestimation of the true vortex number. These concerns can be partially alleviated by computing the winding number around individual plaquettes, but the imperfection of our measure will turn out to reveal interesting aspects of the simulations.

Numerically, we use a bilinear interpolation to extend the field values across each grid face and search for zeros within each face. There are four conditions to impose at the centre of the vortex solution, as each field component is zero there, while only two are necessary to solve for a position using the bilinear interpolation. There are therefore a number of possible ways to pick two compatible conditions, but we have chosen to extract two different measures, one which corresponds to $\phi_1 = 0$ and one which corresponds to $\phi_2 = 0$. This eliminates the issue relating to oscillating vortex configurations (although this effect will reappear later), while making it easier for large fluctuations to contaminate our estimate of the vortex number. The difference between the two gives an indication of the uncertainty, but it remains possible for both measures to be systematically inflated.

\begin{figure}[tbp]
    \centering
    \includegraphics[trim={1cm 1.5cm 1.5cm 0.2cm},clip,width=0.95\linewidth]{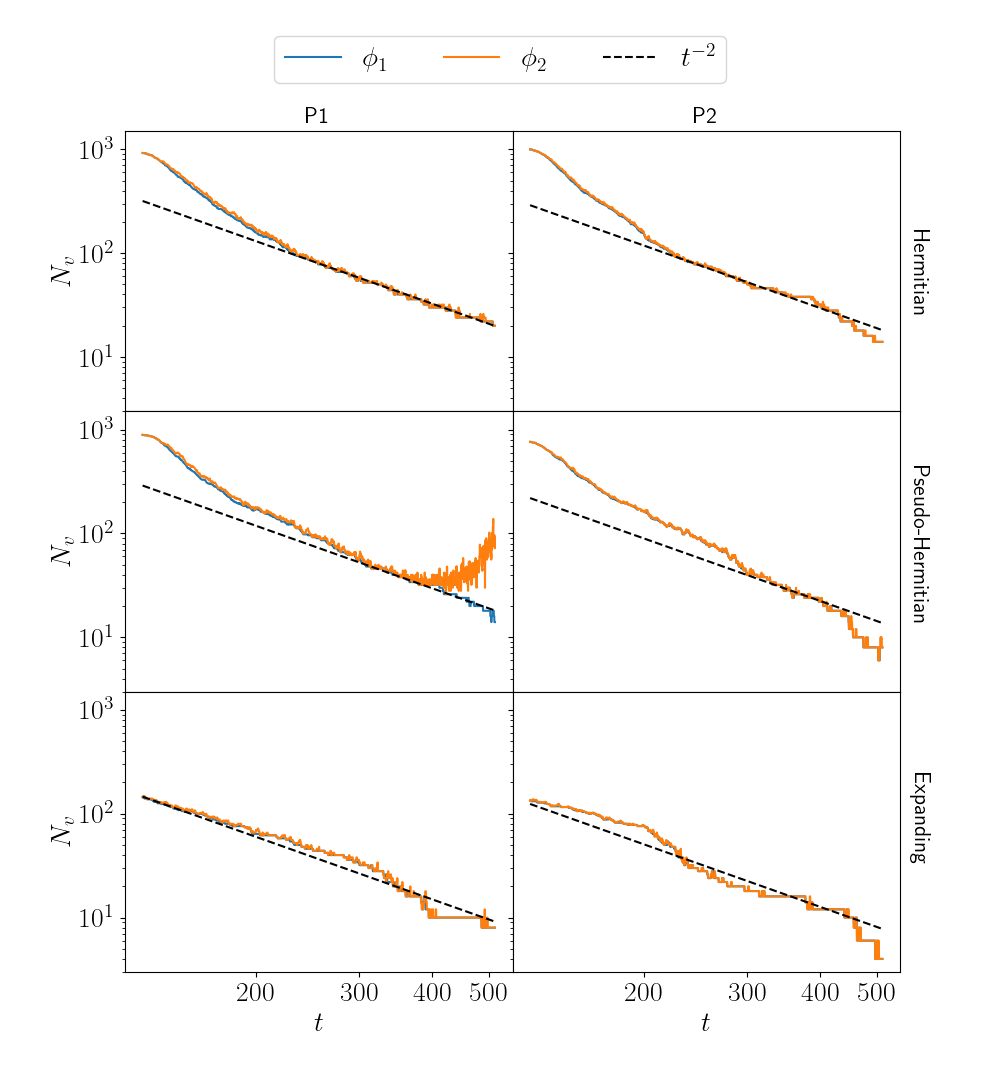}
    \caption{The evolution of the number of vortices, $N_v$, throughout six separate simulations. The top row presents the results of the Hermitian variant of the model in a static universe, the middle row is the pseudo-Hermitian model in a static universe and the bottom row displays the results from a pseudo-Hermitian simulation in an expanding universe under the PRS algorithm. The simulations with a static background experience an artificial damping period until $t=128$, while the expanding case is damped only by Hubble drag. The two columns correspond to the two different parameter sets that we have chosen to investigate in this work: P1 on the left and P2 on the right. We use two different estimators for the number of vortices, which are based on counting the number of locations within the simulation where either $\phi_1$ or $\phi_2$ are zero, since both go to zero at the centre of the static vortex solution. Of course, it is also possible for these conditions to be satisfied if there are fluctuations large enough to contaminate the measurement. Based on these results, we claim that all of the simulations exhibit scaling behaviour throughout the dynamic range that we have probed. We attribute the apparent departure of the $\phi_2$ measure in the pseudo-Hermitian P1 simulation to large fluctuations, the origin of which we examine in more detail throughout the rest of this paper.}
    \label{fig: 2D scaling}
\end{figure}

Our numerical estimates for the evolution of the vortex number are presented in Figure \ref{fig: 2D scaling} for six different simulations. These are organised into the two different parameter sets, P1 and P2 (see Eq.~\eqref{eq: param sets} for their definitions), and three different models:\ the Hermitian and pseudo-Hermitian models in a static background, and the pseudo-Hermitian case in an expanding background, under the PRS algorithm. With the exception of one of the simulations, it is immediately evident that the networks all approach a scaling regime. There are, however, some deviations from scaling towards the end of the simulation, which is to be expected simply because the remaining number of vortices at this stage is very small. In the case of the static background, pesudo-Hermitian P1 simulation, the two measures of the vortex number diverge towards the end of the simulation. This suggests the breakdown of the estimator and, as discussed above, the most likely cause is large fluctuations in $\phi_2$. While the information that it provides about the number of defects is questionable in this regime, it makes a striking statement about the magnitude of fluctuations in the simulation, which is not observed in the others. One interpretation is that this is indicative of the instability that we studied in Ref.~\cite{Battye:2025seo}, although we will see, after a more detailed investigation of the dynamics, that this does not seem to be the case. 

\begin{figure}[tbp]
    \centering
    \subfloat[Hermitian.]{
        \centering
        \includegraphics[trim={3.5cm 2.5cm 4cm 2.5cm},clip,width=0.99\linewidth]{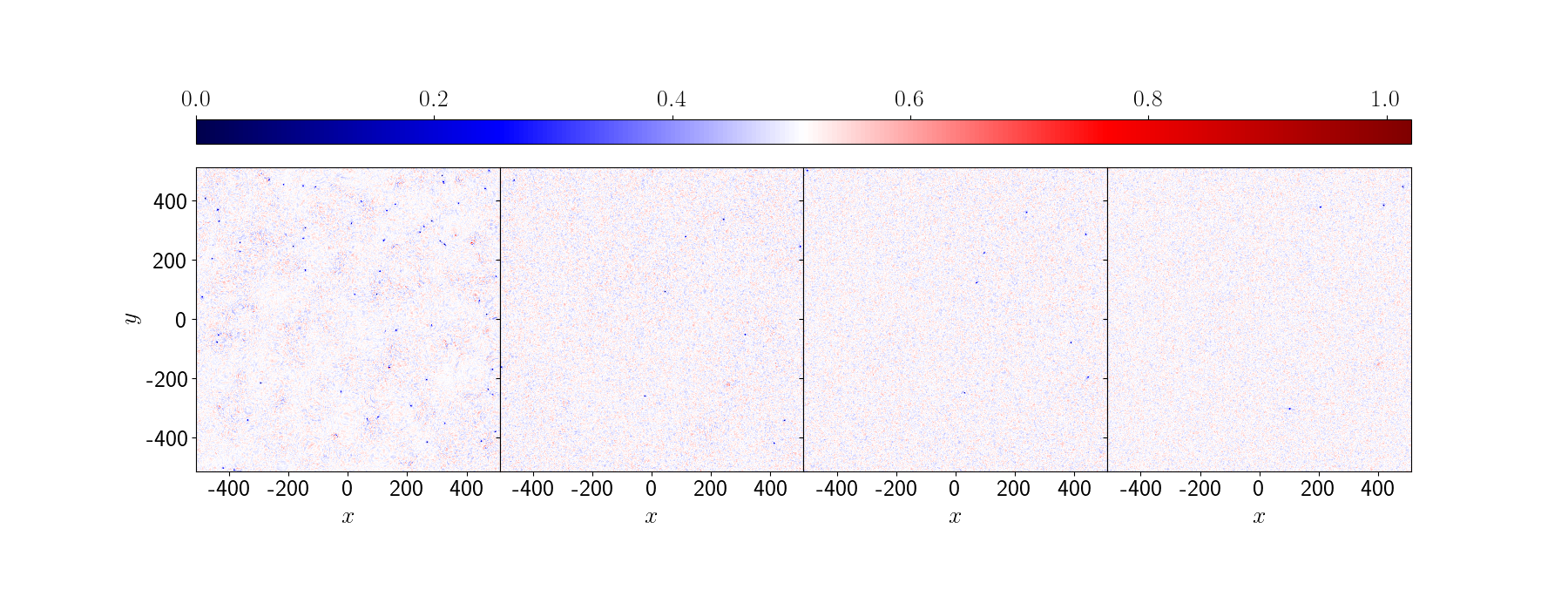}
    }\hfill
    \subfloat[Pseudo-Hermitian.]{
        \centering
        \includegraphics[trim={3.5cm 2.5cm 4cm 2.5cm},clip,width=0.99\linewidth]{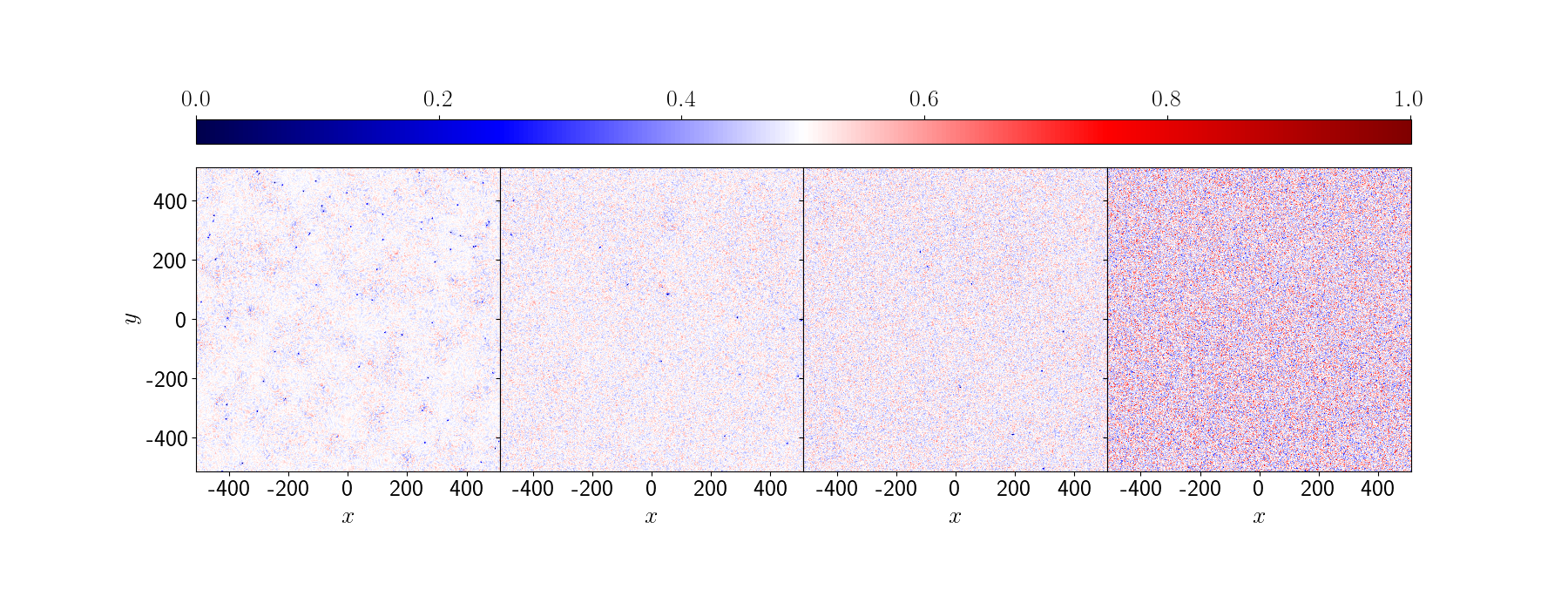}
    }\hfill
    \subfloat[Pseudo-Hermitian in an expanding background.]{
        \centering
        \includegraphics[trim={3.5cm 2.5cm 4cm 2.5cm},clip,width=0.99\linewidth]{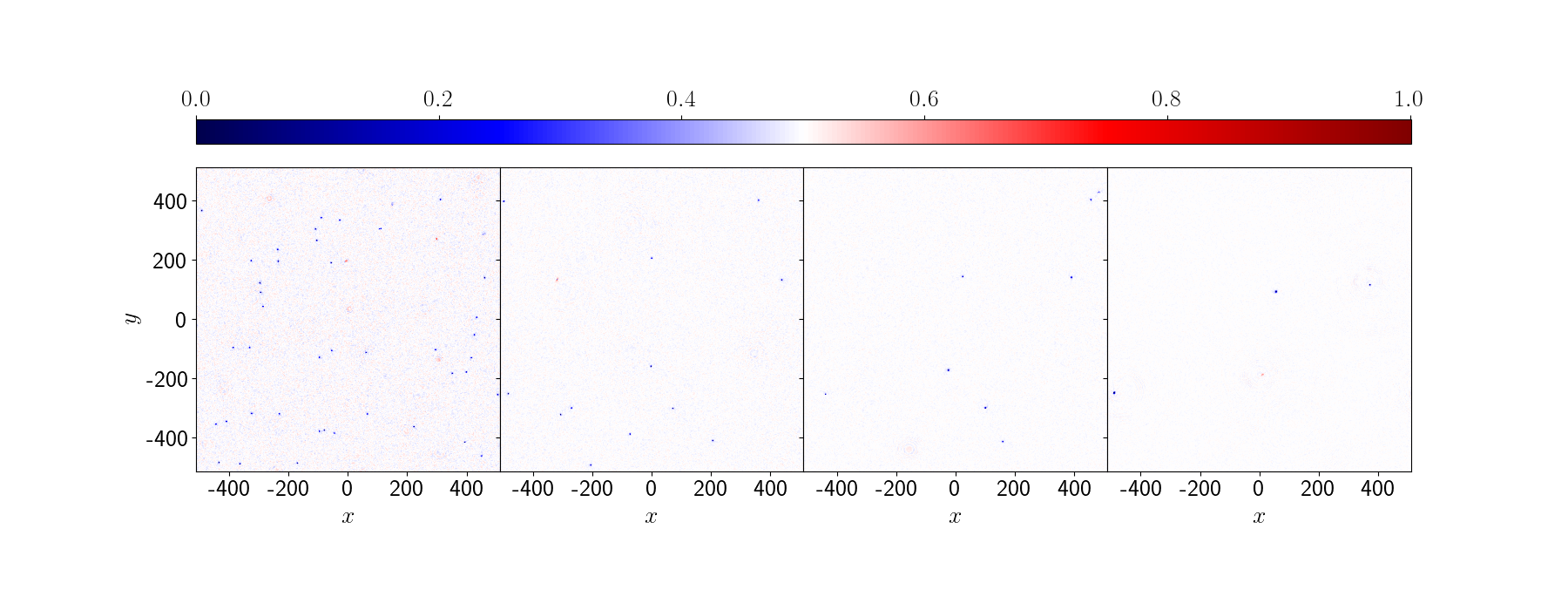}
    }\hfill
    \caption{The combined field magnitude, $|\phi_1|^2 + |\phi_2|^2$, during simulations in parameter set P1. From left to right, the snapshots are taken at $t/t_{\rm LC} = 0.5$, $1$, $1.5$ and $2.5$. The vortices can be identified as the dark blue point-like objects. At later stages of the simulation, energy conservation begins to be increasingly violated in the static background non-Hermitian case, hence we only present snapshots up to $2.5$ light-crossing times, at which point energy is conserved to the $\sim 3\%$ level. The two sets of static universe plots clearly demonstrate the stark differences between the Hermitian and pseudo-Hermitian systems at late times. In both cases, there is evidence that the vortices form, but, in the pseudo-Hermitian case, there is a growing amount of a noise-like feature that obscures the defects. When the background is expanding, this noise is suppressed, and the evolution resembles the standard Hermitian case.}
    \label{fig: 2D static P1}
\end{figure}

\begin{figure}[tbp]
    \centering
    \subfloat[Hermitian.]{
        \centering
        \includegraphics[trim={3.5cm 2.5cm 4cm 2.5cm},clip,width=0.99\linewidth]{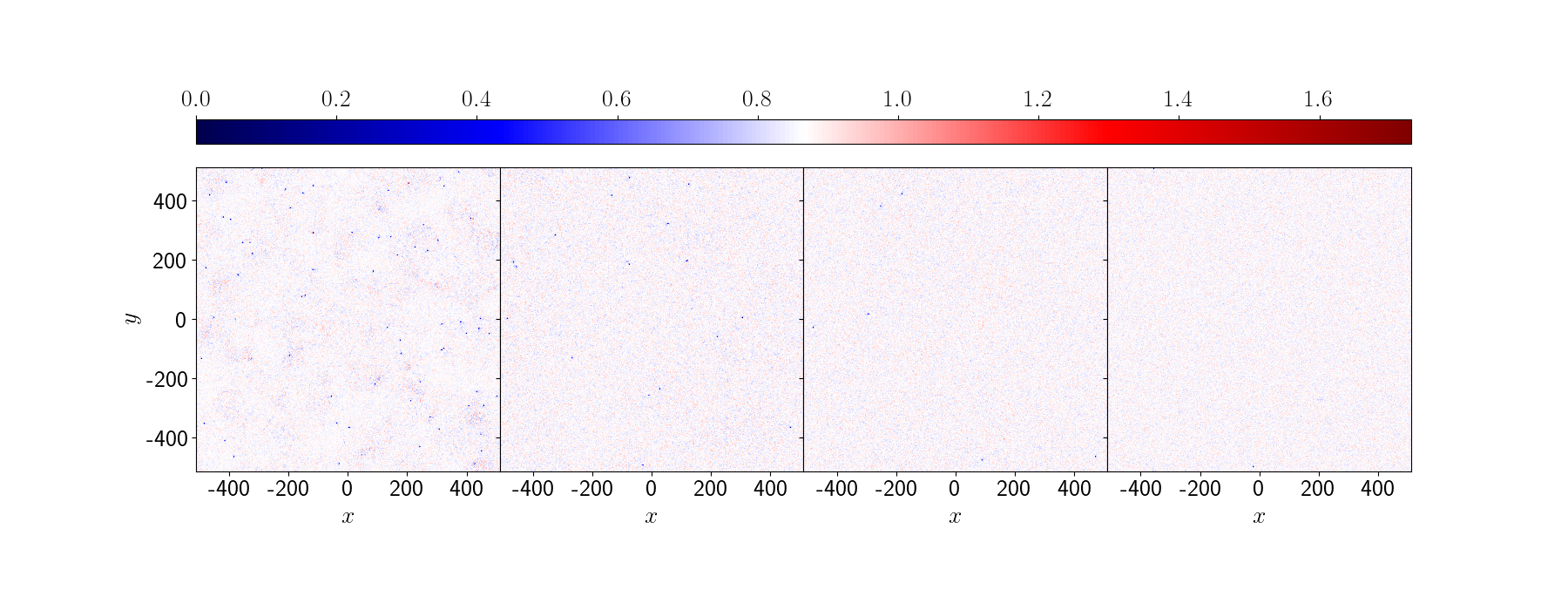}
    }\hfill
    \subfloat[Pseudo-Hermitian.]{
        \centering
        \includegraphics[trim={3.5cm 2.5cm 4cm 2.5cm},clip,width=0.99\linewidth]{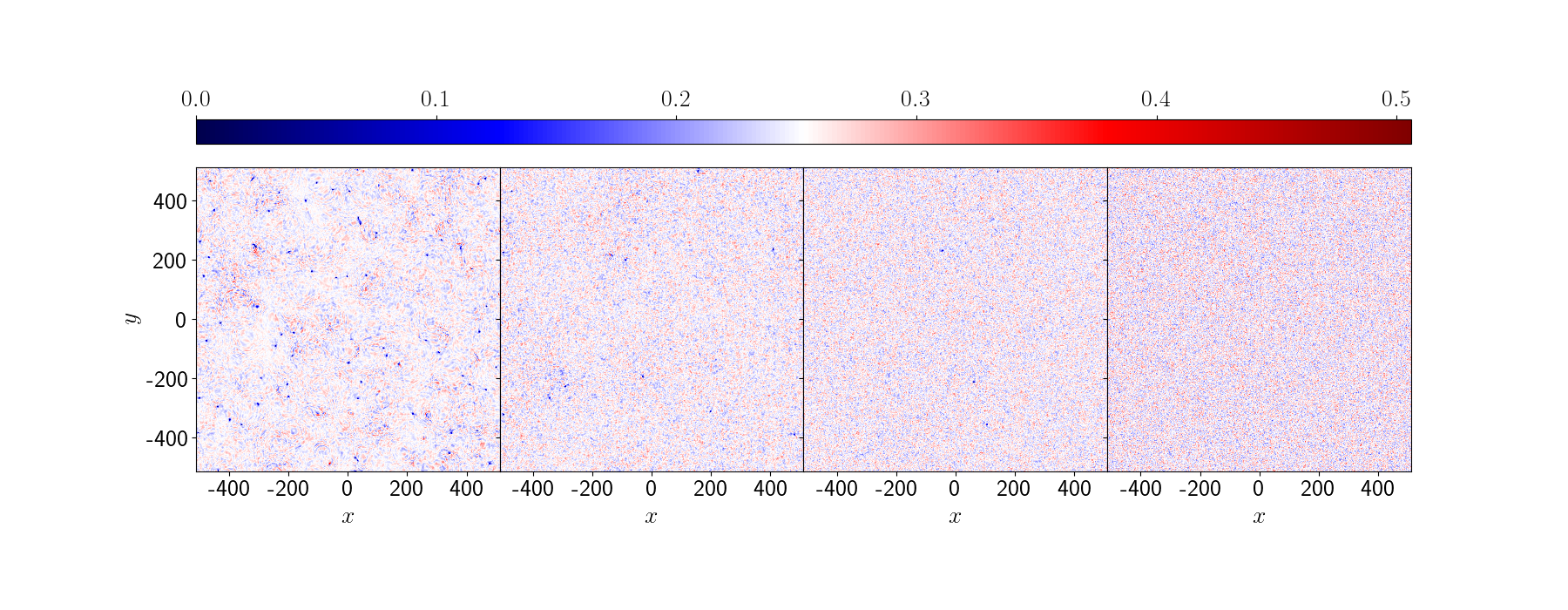}
    }\hfill
    \subfloat[Pseudo-Hermitian in an expanding background.]{
        \centering
        \includegraphics[trim={3.5cm 2.5cm 4cm 2.5cm},clip,width=0.99\linewidth]{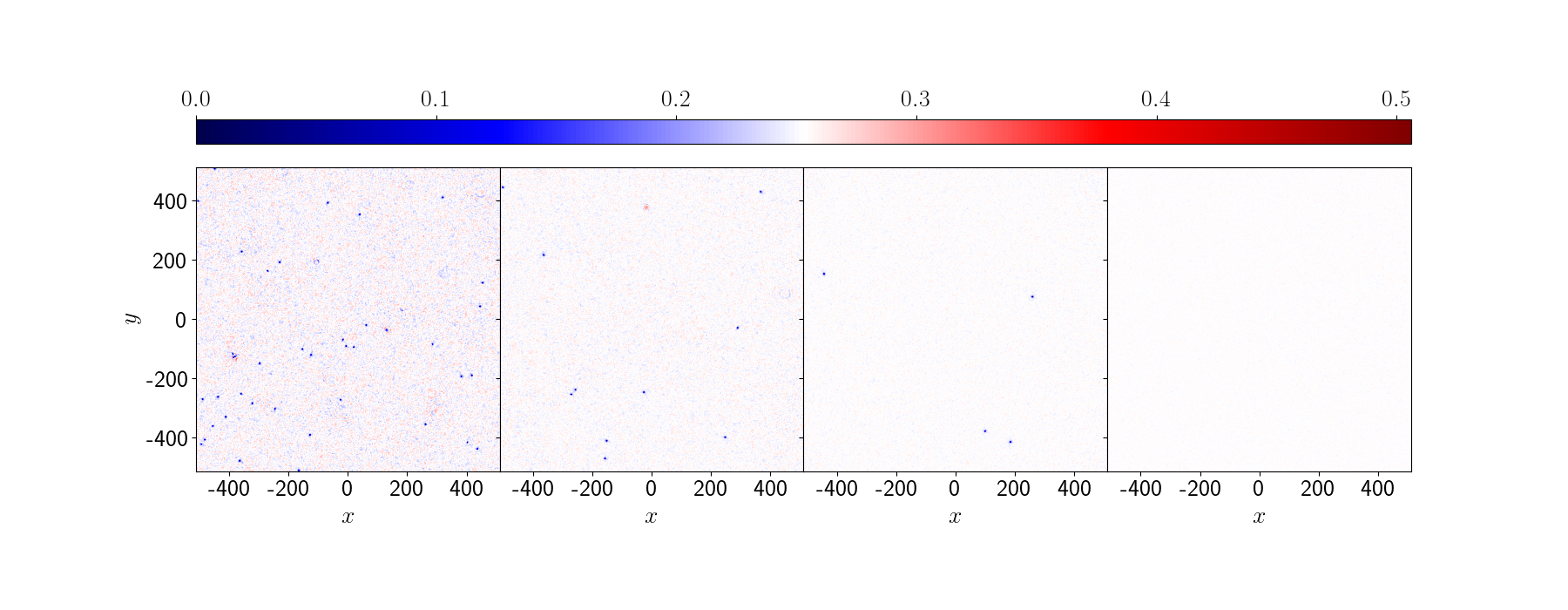}
    }\hfill
    \caption{The combined field magnitude, $|\phi_1|^2 + |\phi_2|^2$, during simulations in parameter set P2. From left to right, the snapshots are taken at $t/t_{\rm LC} = \frac{1}{2}$, $1$, $2$ and $4$, which shows a broader dynamic range than the P1 model. This was possible because energy remained conserved in the static background pseudo-Hermitian simulation to $\sim 1\%$ precision at up to four light-crossing times. Nevertheless, there appears to be many similarities here with the P1 system and the primary feature with which they differ appears to be that the emergence of the noisy late time behaviour takes place over longer time scales. The presence of the growing fluctuations in this model, coupled with its continued growth once there is no remaining evidence of any vortices, is difficult to explain based on the previously reported vortex instabilities alone \cite{Battye:2025seo}.}
    \label{fig: 2D static P2}
\end{figure}

With this in mind, in Figures \ref{fig: 2D static P1} and \ref{fig: 2D static P2}, we present four snapshots of the combined field magnitude, $|\phi_1|^2 + |\phi_2|^2$, progressing from left to right. The former focuses solely on parameter set P1, while the latter displays the P2 simulations, with the sub-plots used to compare the three model variants. The heat map is capped at a maximum value corresponding to twice the vacuum expectation value of the combined magnitude --- any values above this scale will also appear dark red. In order to track the growth of any instabilities or fluctuations, which are expected to grow over relatively long timescales, we run these simulations far beyond the light-crossing time, up to $4t_{\rm LC}$. However, in the case of the P1 simulations, we only present snapshots up to $2.5 t_{\rm LC}$, as the growing power on small scales increasingly escapes the resolution of our simulation grid, leading to a violation of energy conservation. We therefore choose to cut off the results at this time, when the violation of energy conservation is at the $\sim 3\%$ level. Convergence tests show that increasing the resolution, by halving all lattice spacings and timesteps, delays the breakdown of energy conservation, but the growth of the background fluctuations remains, suggesting that this is a physical phenomenon rather than a numerical artefact.

In both Hermitian models, it is clear that defects form and there is a subsequent attraction between vortices and anti-vortices, which ultimately results in annihilation and a reduction in their number density, as expected in order to maintain scaling.  By the final snapshot, there is, at most, a few solitons remaining with the rest of the box containing what appears to be small fluctuations about the vacuum. In contrast, the pseudo-Hermitian models also show some evidence of the formation of vortices at earlier times, but it becomes increasingly unclear if they remain present at later times as there is an increasingly large density of fluctuations compared to the Hermitian case. Since this growth continues late into the simulations, when there are fewer vortices, and happens in both parameter sets, there is little to indicate that this phenomenon is connected to the previously identified instability of strings in P1. Between the two parameter sets, the Hermitian systems behave in a very similar manner, with few notable differences distinguishing the two simulations. The two pseudo-Hermitian systems on the other hand are noticeably distinct by the final snapshot. While the density of fluctuations is still increasing in both systems, it appears to progress at a slower pace in parameter set P2.

Our interpretation of these results is that there is an additional instability in these simulations, separate from the string instability previously discussed, which prevents the system from approaching the vacuum at late times. It has been shown in Ref.~\cite{Begun:2022ufc} that both parameter sets have a perturbatively stable vacuum state and there is only an instability about the background of the vortex in P1. This is indicative of a non-linear process, which is not hard to excite in our simulations because the fields can have large excitations away from either the vacuum state or the vortex solutions. Such an effect would be very difficult to explain from a phenomenological perspective.

However, the final set of simulations indicates that an expanding background is able to tame this runaway instability. In this case, the evolution is reminiscent of typical vortex simulations, like the Hermitian variants, and there is no evidence of growing fluctuations. The introduction of Hubble damping into the equations of motion appears to be sufficient to suppress this phenomenon and presumably any other source of sufficient friction would perform a similar role.

\subsection{3D}

Let us now examine the 3D case, where the point-like vortices that dynamically formed in the 2D simulations should form into extended one-dimensional objects, typically referred to as cosmic strings. For our simulation grid, we have retained the use of a spacing of $\Delta x = 0.25$ in all directions, a timestep of $\Delta t = 0.05$, and periodic boundary conditions at all boundaries. Naturally, these simulations are more computationally taxing, so we have reduced the number of points in each dimension down to $512$. This means that the light-crossing time is reduced by a factor of 8 compared to the 2D simulations. Regardless, we continue to apply artificial damping to the static background simulations until $t=\frac{1}{4}t_{\rm LC}$, in order to retain a sufficient period of genuine dynamical evolution.

\begin{figure}[btp]
    \centering
    \subfloat[Hermitian, $t=\frac{1}{2}t_{\rm LC}$.]{
        \centering
        \includegraphics[trim={4cm 2.8cm 4.5cm 5.8cm},clip,width=0.32\linewidth]{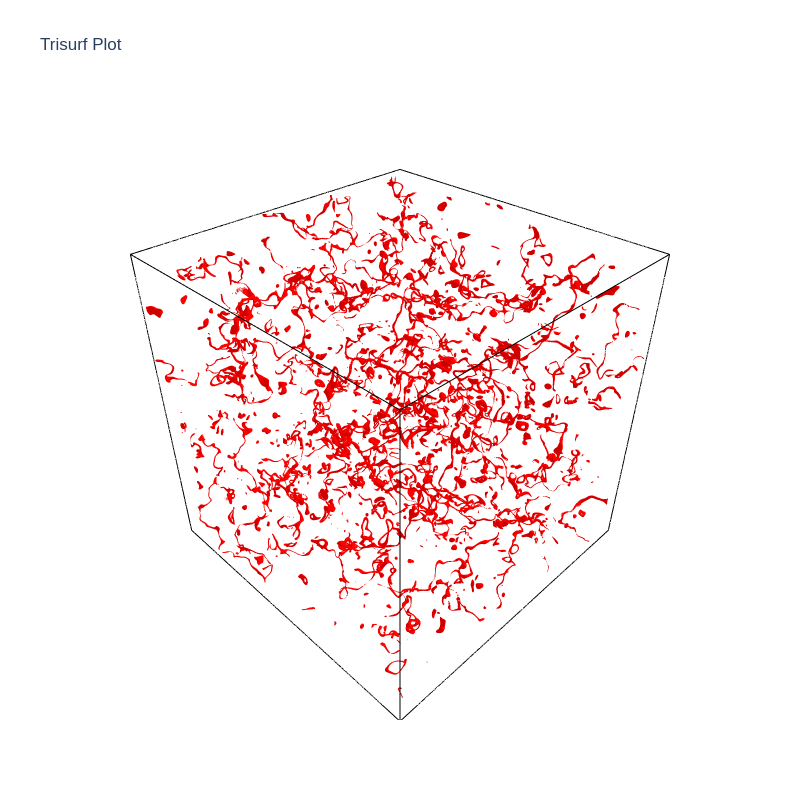}
    }\hfill
    \subfloat[Pseudo-Hermitian, $t=\frac{1}{2}t_{\rm LC}$.]{
        \centering
        \includegraphics[trim={4cm 2.8cm 4.5cm 5.8cm},clip,width=0.32\linewidth]{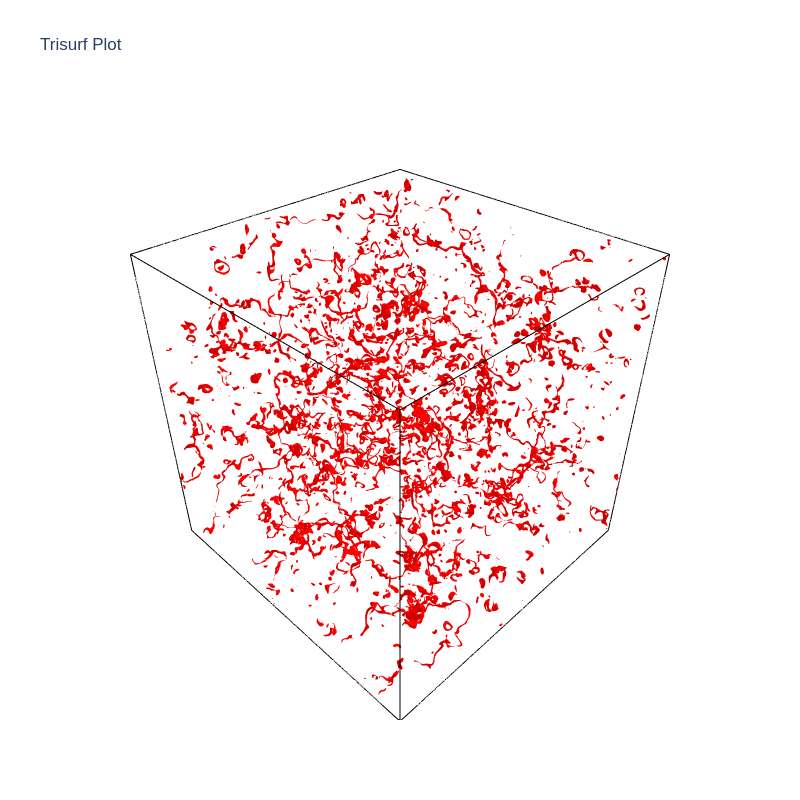}
    }\hfill
    \subfloat[Expanding, $t=\frac{1}{2}t_{\rm LC}$.]{
        \centering
        \includegraphics[trim={4cm 2.8cm 4.5cm 5.8cm},clip,width=0.32\linewidth]{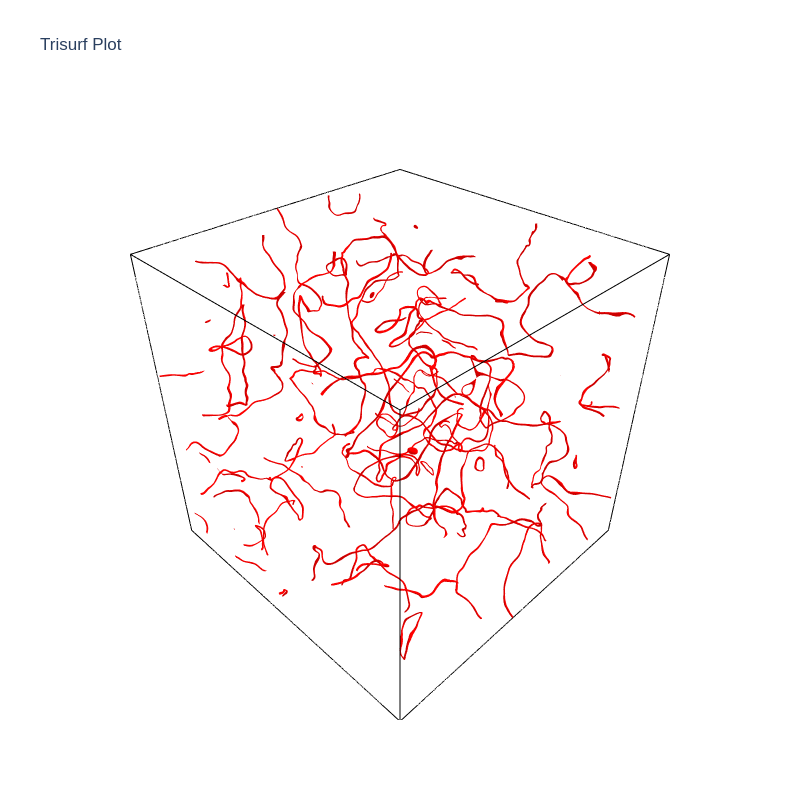}
    }\hfill
    \subfloat[Hermitian, $t=t_{\rm LC}$.]{
        \centering
        \includegraphics[trim={4cm 2.8cm 4.5cm 5.8cm},clip,width=0.32\linewidth]{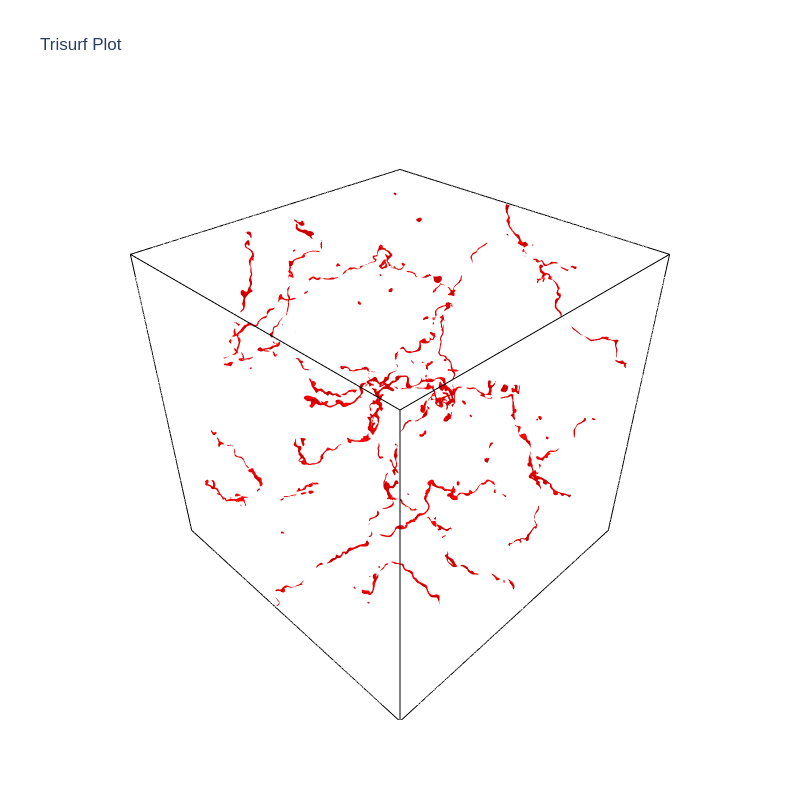}
    }\hfill
    \subfloat[Pseudo-Hermitian, $t=t_{\rm LC}$.]{
        \centering
        \includegraphics[trim={4cm 2.8cm 4.5cm 5.8cm},clip,width=0.32\linewidth]{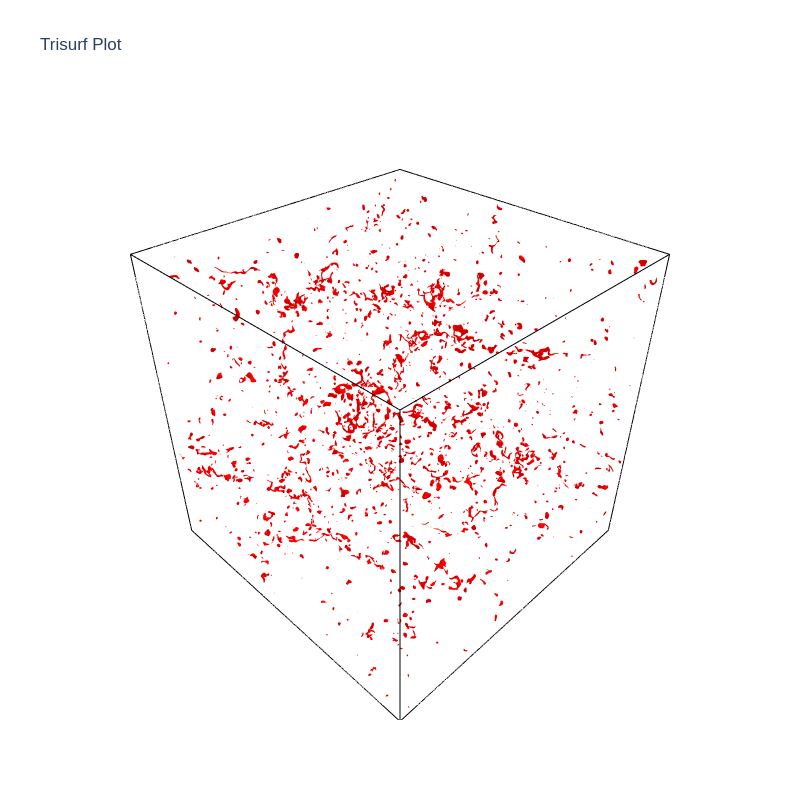}
    }\hfill
    \subfloat[Expanding, $t=t_{\rm LC}$.]{
        \centering
        \includegraphics[trim={4cm 2.8cm 4.5cm 5.8cm},clip,width=0.32\linewidth]{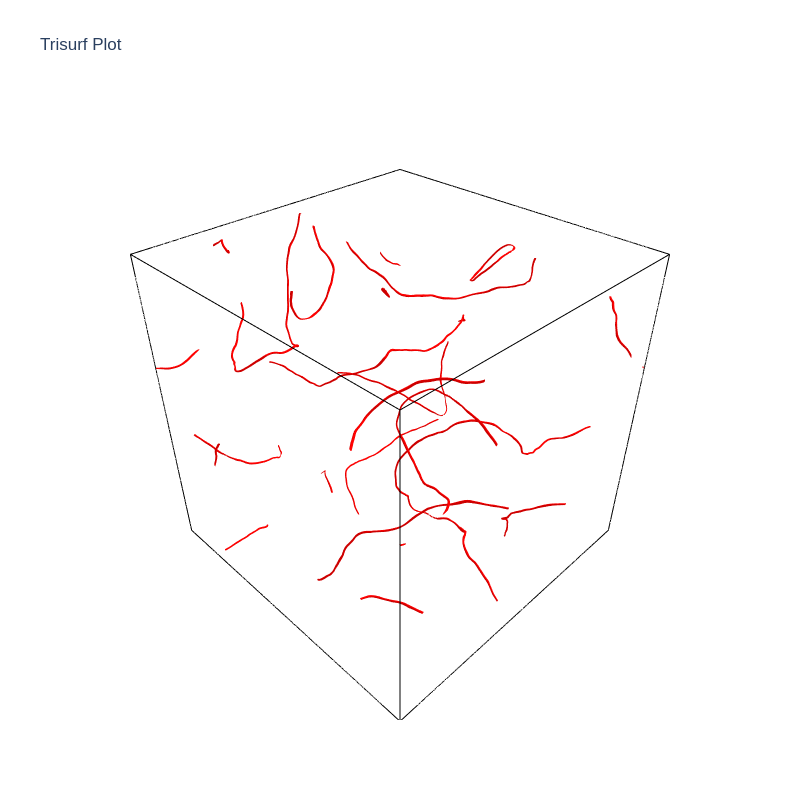}
    }\hfill
    \caption{Isosurfaces of $|\phi_1|^2 + |\phi_2|^2 = \frac{1}{20}(v_1^2 + v_2^2)$, where $v_a$ are the vacuum values of the fields, in three sets of simulations using parameter set P1. Snapshots are taken at $t=\frac{1}{2}t_{\rm LC}$ (top row) and $t=t_{\rm LC}$ (bottom row). All of these simulations start from the same initial conditions, which is why similarities can be seen in the distribution of strings. The static background, pseudo-Hermitian simulation again shows evidence of growing fluctuations throughout the simulation volume, which is not present in the other two simulations.}
    \label{fig: P1 network snapshots}
\end{figure}

In three dimensions, we choose to extract information from the evolution by examining isosurfaces of the combined magnitude. Similar to the measurement of $N_v$ in the two-dimensional case, these isosurfaces do not necessarily only indicate the presence of strings, but this is less problematic here because we are only aiming for a qualitative visualisation. In most cases, strings can be identified by eye based on their line-like geometry. It is, however, possible to see breaks in these lines, which should not be interpreted as end points of the strings. Strings cannot terminate for topological reasons, so all strings in our periodic simulations are closed, either by forming loops or by wrapping around the grid. Rather, since we are using the combined magnitude, they most likely correspond to the oscillating excited states that we discussed earlier.

In Figure~\ref{fig: P1 network snapshots}, we present these results for the P1 simulations at two snapshots, $t_{\rm LC}/2$ and $t_{\rm LC}$, with isosurfaces defined by $|\phi_1|^2 + |\phi_2|^2 = \frac{1}{20}(v_1^2 + v_2^2)$. Here, $v_a$ are the vacuum expectation values of the two fields. As in the 2D scenario, this is repeated across three different models. It is clear in all cases that strings do dynamically form in these simulations, although there is substantially more noise in the static universe simulations. By the light-crossing time, the isosurfaces do not obviously seem to indicate the existence of strings in the peusdo-Hermitian, static P1 case but in the other two simulations they remain immediately recognisable. This is most likely a consequence of the growing background oscillations that were present in the 2D simulations --- whether or not the strings have actually been destroyed or simply hidden underneath the noise is hard to distinguish. The distribution seen in the Hermitian simulation and the expanding, pseudo-Hermitian cases are quite similar, with the most noticeable difference being the presence of break-points along the isosurfaces in the former. This supports our interpretation of these features as due to excited, oscillating states, which are suppressed in the expanding universe due to Hubble damping.

\begin{figure}[btp]
    \centering
    \subfloat[Hermitian, $t=\frac{1}{2}t_{\rm LC}$.]{
        \centering
        \includegraphics[trim={4cm 2.8cm 4.5cm 5.8cm},clip,width=0.32\linewidth]{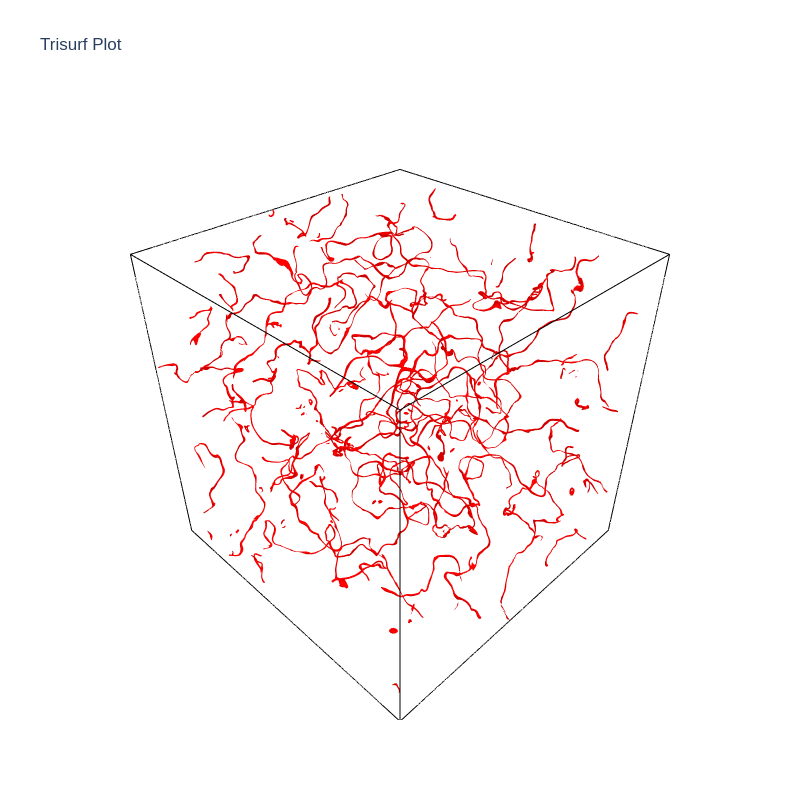}
    }\hfill
    \subfloat[Pseudo-Hermitian, $t=\frac{1}{2}t_{\rm LC}$.]{
        \centering
        \includegraphics[trim={4cm 2.8cm 4.5cm 5.8cm},clip,width=0.32\linewidth]{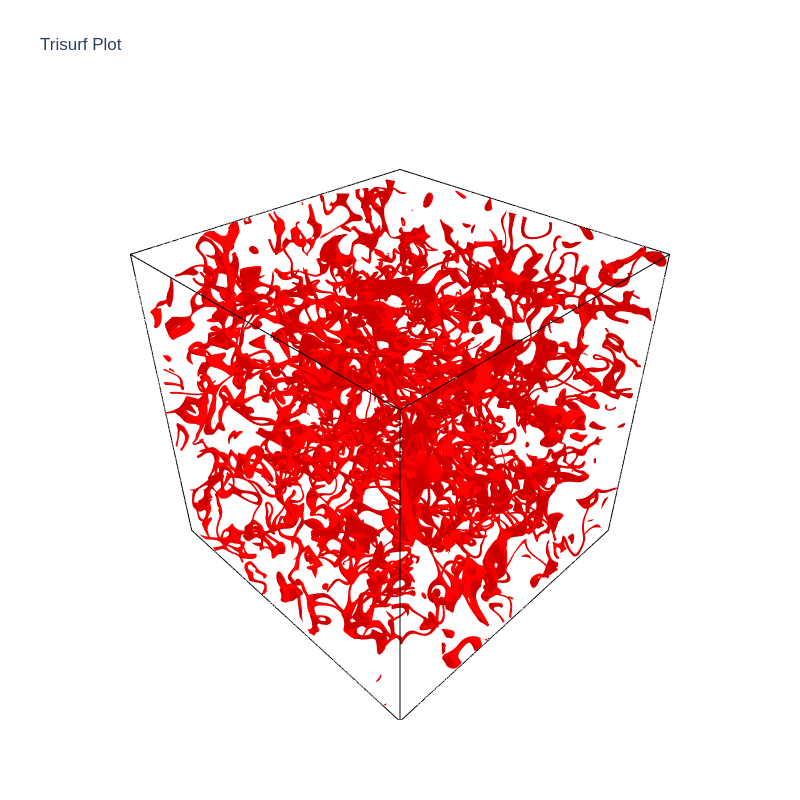}
    }\hfill
    \subfloat[Expanding, $t=\frac{1}{2}t_{\rm LC}$.]{
        \centering
        \includegraphics[trim={4cm 2.8cm 4.5cm 5.8cm},clip,width=0.32\linewidth]{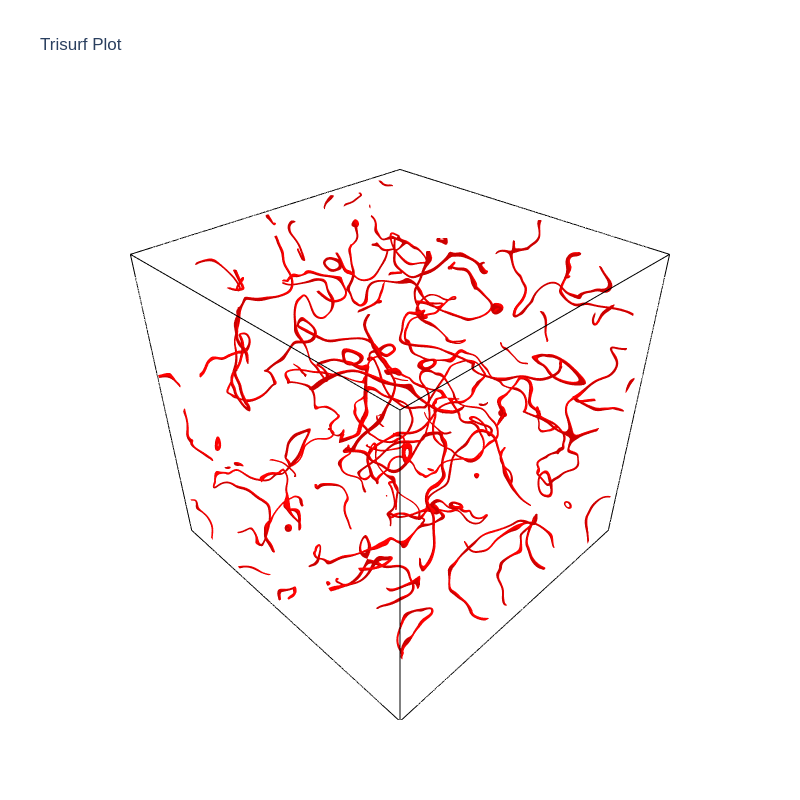}
    }\hfill
    \subfloat[Hermitian, $t=t_{\rm LC}$.]{
        \centering
        \includegraphics[trim={4cm 2.8cm 4.5cm 5.8cm},clip,width=0.32\linewidth]{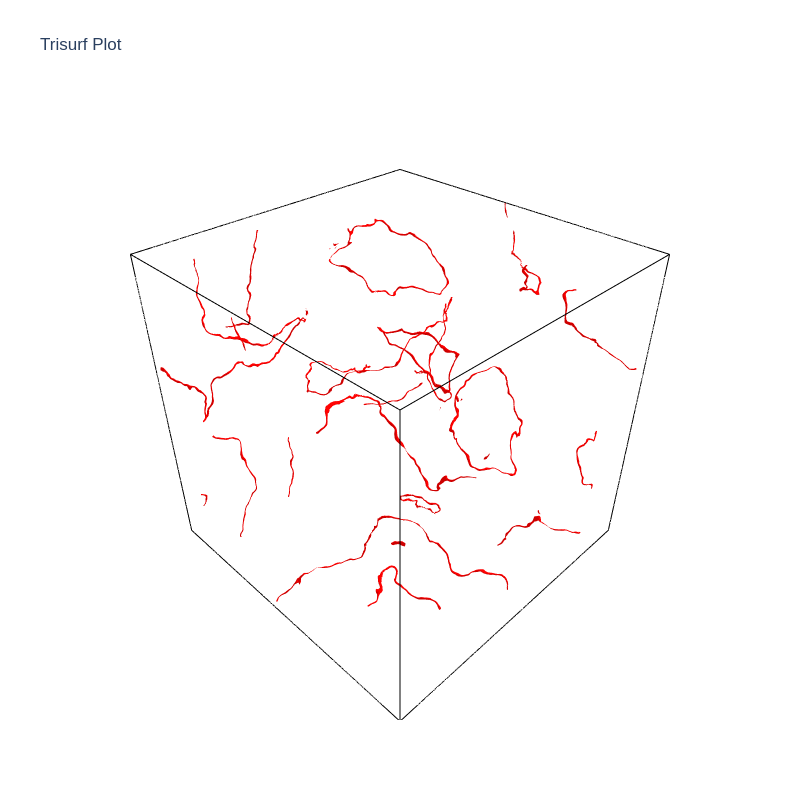}
    }\hfill
    \subfloat[Pseudo-Hermitian, $t=t_{\rm LC}$.]{
        \centering
        \includegraphics[trim={4cm 2.8cm 4.5cm 5.8cm},clip,width=0.32\linewidth]{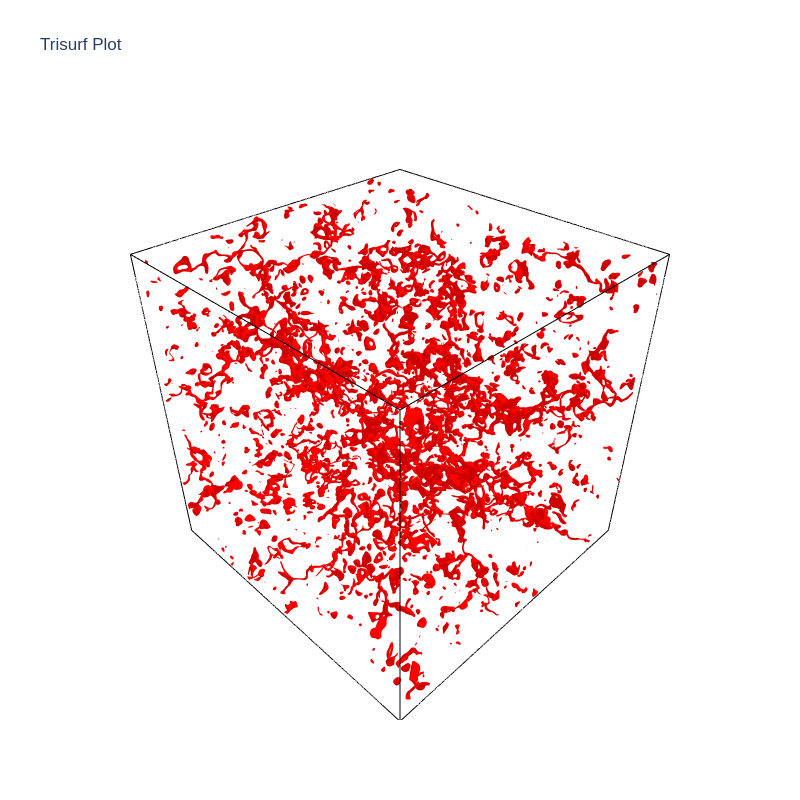}
    }\hfill
    \subfloat[Expanding, $t=t_{\rm LC}$.]{
        \centering
        \includegraphics[trim={4cm 2.8cm 4.5cm 5.8cm},clip,width=0.32\linewidth]{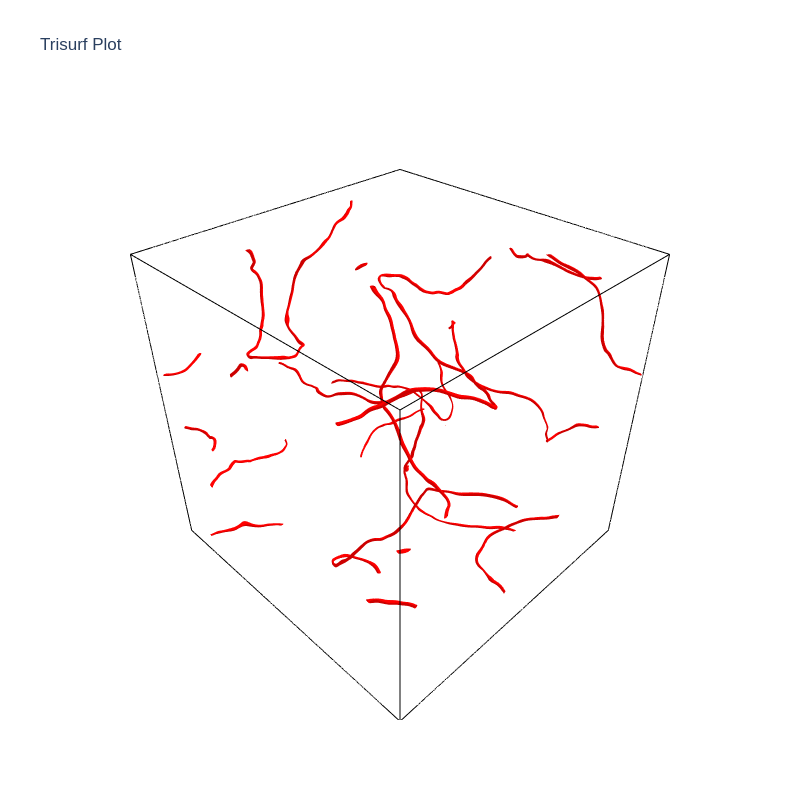}
    }\hfill
    \caption{Isosurfaces taken during simulations of parameter set P2, with the layout of the plots remaining the same as in Figure \ref{fig: P1 network snapshots}. The comparison between the three different models makes for a qualitatively similar picture to the P1 case, but there is a noticeably larger fluctuation density in the middle plots. This is actually consistent with the 2D simulations, where the background density of fluctuations is larger in the P2 case, at early times, than in parameter set P1, although it grows more slowly.}
    \label{fig: P2 network snapshots}
\end{figure}

For the sake of comparison, we also present a similar selection of isosurfaces, but now for parameter set P2, in Figure~\ref{fig: P2 network snapshots}. A similar relationship emerges from these simulations as in the previous parameter set, and the developing noise in the static, pseudo-Hermitian scenario starkly contrasts with the other two simulations. Let us emphasise once more that this process takes place in these simulations despite there being no expectation of an instability about either the vortex solutions or the vacuum state. There does seem to be evidence in this case that the strings are not destroyed by this effect, at least by the final stage of the simulation, as it is easier to identify line-like structures that are still present in the isosurfaces taken at the light-crossing time. Interestingly, the density of fluctuations is significant compared to the P1 simulations, even by the light-crossing time, despite seemingly being associated with longer timescales in the 2D simulations. However, on closer inspection of the 2D results, there is a larger amount of background noise in the earlier stages of the  P2 simulation, even though it grows at a faster rate in the P1 simulations. Therefore, this aspect of the 3D simulations is consistent with the 2D versions.

\section{Conclusions}

Through numerical simulations in two and three spatial dimensions, we have shown that networks of topological defects --- vortices and strings, respectively --- form dynamically from random initial conditions in a pseudo-Hermitian complex scalar field theory with spontaneous symmetry breaking. On a static background spacetime, we have shown that the pseudo-Hermitian model differs substantially from a related Hermitian model due to the presence of a dynamical instability. There were already hints that this would be the case from previous results on individual vortices \cite{Battye:2025seo} but, crucially, this behaviour arises in both parameter sets, suggesting that the origin is different here. The stability of isolated vortex solutions, therefore, does not appear to dictate the behaviour of strings formed dynamically following a phase transition. 

While it remains unclear whether the observed instability ultimately destroys or just obfuscates the network, we have seen evidence that it can be tamed by background expansion. This is based upon simulations that used the PRS algorithm, which isolate the effect of Hubble friction from time-varying length scales that would be seen in a more realistic simulation of an expanding universe. It seems unlikely that this missing aspect of the model would reintroduce the instability, but this should be verified in future works with more powerful simulations that can resolve the strings across a larger dynamic range. Additionally, it is always possible that the instability could re-emerge at later times, and our simulations simply don't run for long enough to see this happen. Nevertheless, if we ignore these caveats and assume that our simulations do indeed capture the realistic physics, one then obtains a phenomenologically relevant evolution of the network, which is consistent with the $t^{-2}$ scaling of the number of vortices, as seen for Hermitian theories. This motivates further study of non-perturbative solutions and nonlinear dynamics in pseudo-Hermitian field theories. 

\begin{acknowledgments}
    The authors thank Maxim Chernodub for helpful discussions and would like to acknowledge the assistance given by Research IT and the use of the Computational Shared Facility at The University of Manchester. This work was supported by the Science and Technology Facilities Council (STFC) [Grant No.~ST/X00077X/1]; a UKRI Future Leaders Fellowship [Grant Nos.~MR/V021974/2 and UKRI4729]; the International Exchanges project of the Royal Society No.~IES\textbackslash R3\textbackslash203069; and by the International Emerging Actions (IEA) project ``Non-Hermitian field theories for particle and solid-state physics / TH\'ECHNO'' of CNRS.
\end{acknowledgments}

\section*{Data Access Statement}
    
Data will be made available on request.

\bibliography{refs.bib}
\bibliographystyle{apsrev4-1}

\end{document}